%% file: main.tex
\documentclass[sigconf,10pt,nonacm]{acmart}

\AtBeginDocument{%
  }

\setcopyright{none}
\renewcommand\footnotetextcopyrightpermission[1]{} %
\usepackage{bbm}
\usepackage{enumitem}
\usepackage{pifont} %

\usepackage[capitalise,noabbrev]{cleveref}
\crefformat{section}{\S#2#1#3} \crefformat{subsection}{\S#2#1#3} \crefformat{subsubsection}{\S#2#1#3}

\newcommand{\stepno}[1]{\ding{\numexpr181+#1\relax}}

\begin{document}

\title{Aperture: A Zero-Streaming Edge-Cloud System for Open-World Video Queries}

\makeatletter\def\@authorfont{\Large}\makeatother %
\author{Miao Zhang$^{1}$, Ruixiao Zhang$^{2}$, Yifei Zhu$^{3}$, Guanzhen Wu$^{1}$, Linfeng Shen$^{1}$, Jiangchuan Liu$^{1}$}
\affiliation{\institution{$^{1}$Simon Fraser University \quad $^{2}$University of Illinois Urbana-Champaign \quad $^{3}$Shanghai Jiao Tong University\\ \normalsize\texttt{\{mza94, gwa52, linfengs, jcliu\}@sfu.ca, ruixiao.cs.zhang@gmail.com, yifei.zhu@sjtu.edu.cn}}\country{}}
\renewcommand{\shortauthors}{Miao Zhang, Ruixiao Zhang, Yifei Zhu, Guanzhen Wu, Linfeng Shen, and Jiangchuan Liu}

\begin{abstract}
Vision-language models enable open-world queries over video recorded by mobile platforms such as vehicles and robots, but the evidence a future query needs is unknown during recording. To avoid spending scarce uplink bandwidth on video that may never be queried, a zero-streaming architecture keeps recordings on the device and uploads evidence only when a query arrives. During recording, the device can build an index that later retrieves candidate frames or captions to upload. Our measurements on an edge-cloud testbed show that retrieved frames are costly to upload and can miss relevant evidence, while short, sparse captions from a compact on-device model remain useful for answering and localization despite omitting visual details. Motivated by these findings, we present Aperture, a zero-streaming edge-cloud system that builds linked visual and text indexes on the device at recording speed and coordinates evidence selection under a given latency budget. Temporal links between the two indexes let visual retrieval select captions and let captions guide the retrieval of the corresponding frames. At query time, the cloud model first answers from selected captions, and its calibrated confidence decides whether to escalate to pixel evidence. For escalated queries, the cloud model reuses its state from caption answering to localize the evidence without rereading the captions, while independent device retrieval extends the search beyond the uploaded text. Predicted device, transmission, and inference times determine how many frames to upload within the remaining latency budget. On a real-device prototype, Aperture improves answer accuracy on CG-Bench and Video-MME by 3.2 and 3.1 percentage points and reduces mean uplink data per query by 44\% and 64\%, respectively, relative to a baseline that fetches frames for every query under the same latency budget. Both advantages persist across the tested latency budgets, uplink rates, and cloud models.
\end{abstract}

\maketitle

\input{sections/introduction}

\input{sections/motivation}
\input{sections/design}
\input{sections/implementation}
\input{sections/evaluation}
\input{sections/conclusion}

\clearpage
\balance
\bibliographystyle{ACM-Reference-Format}
\bibliography{reference}

\end{document}

%% file: sections/introduction.tex
\section{Introduction}
\label{sec:intro}

\begin{figure}[t]
  \vspace*{8pt}%
  \centering
  \includegraphics{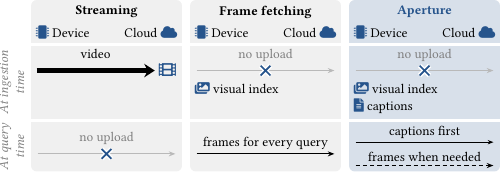}%
  \caption{What crosses the uplink in three designs for open-world queries about recorded video.}
  \label{fig:teaser}
\end{figure}

Cameras record far more video than anyone watches, and many queries over it are \emph{retrospective}, about video that has already been recorded. Applying accurate models to every frame is computationally expensive~\cite{kang2017noscope, han2016mcdnn}, and doing so in advance wastes work because most recorded video is never queried~\cite{xu2021diva, hsieh2018focus}. A decade of systems work has therefore pursued low query latency at low cost, within a bounded loss of accuracy~\cite{hsieh2018focus, agarwal2023boggart}. These systems build a cheap index when the video is ingested~\cite{hsieh2018focus, agarwal2023boggart} or train small models specialized to the query~\cite{kang2017noscope, kang2020blazeit}, so that the expensive model runs on only a small part of the video. When edge cameras record the video and the cloud analyzes it, uploading the video becomes a cost as well~\cite{li2020reducto, zhang2022casva, liu2022adamask}. Zero-streaming systems such as DIVA~\cite{xu2021diva} thus keep the video in the camera's storage, build a sparse index while recording, and contact the cloud only when a query arrives.

What makes most of these techniques possible is that the task is known in advance. In object detection~\cite{zhang2017videostorm, du2020server}, for example, a query names classes from the model's fixed vocabulary~\cite{redmon2018yolov3, lin2014coco}. Ingestion can therefore be \emph{task-informed}. The system may not know the query when the video is ingested, but it knows which classes a query can name, and it indexes the video by these classes~\cite{hsieh2018focus, xu2021diva}. Systems that upload the video likewise compress the pixels for the model that consumes them~\cite{du2020server, liu2022adamask} or drop frames while meeting the task's accuracy requirements~\cite{li2020reducto}. A known task thus determines which content a system indexes, keeps, and uploads.

Vision-language models (VLMs)~\cite{liu2023visual, qwen3.5} change what a query is. With a VLM, users pose natural-language queries about any object, event, or relation in their recordings~\cite{grauman2022ego4d, yan2025ava, alam2026memolens}, asking where a tool was left or what was written on a whiteboard. For such \emph{open-world} queries, ingestion can no longer be task-informed. While the video is recorded, the system does not know what a later query will concern, so a frame that it drops or a detail that it compresses away may be the evidence that the query needs, and no fixed vocabulary covers what a query can name. This reopens a basic question for an edge-cloud system. What should the device keep and index, what should cross the network, and when?

Keeping the video on the device preserves the evidence that a later query may need. As \cref{fig:teaser} illustrates, a zero-streaming design uploads nothing until a query arrives, so that the query can guide what crosses the network. With limited uplink bandwidth and most recorded video never queried, zero-streaming is a natural choice for retrospective open-world queries.

What remains open is the index that the device builds while it records. Existing work offers \emph{query-agnostic} indexes built from frame embeddings, from text, or from both. A visual index holds frame embeddings of an image-text encoder, and the frames retrieved for a query are given to the VLM. Venus~\cite{ye2026venus} keeps such an index on an edge device and uploads frames for every query. This is costly, and retrieved frames often miss the evidence, because the frames that most resemble a query need not be the frames that show its answer. A text index holds captions that a model writes of the video~\cite{zhang2024simple, ataallah2024goldfish, ma2025drvideo, cai2026cfd} or an event graph built from such descriptions~\cite{yan2025ava}, and it serves to answer a query, to locate further evidence, or both. A caption is orders of magnitude smaller than the clip it describes, but it is lossy and can omit appearance, spatial layout, and on-screen text. When the text is also used to locate the frames, a segment can be missed if its caption does not mention what the query refers to.

Neither modality replaces the other. Video agents and retrieval-augmented generation for long videos have shown that text and pixels are complementary, both for locating the evidence and for answering the query~\cite{fan2024videoagent, lian2026mmmem, lee2026carve, yeo2026worldmm, ren2026videorag}. Yet these systems, as well as a recent prototype for augmented-reality glasses~\cite{zhu2026arglasses}, rely on server or cloud resources to build all or part of their indexes, in most cases offline. They thus leave open how a resource-constrained recording device can build both indexes itself while it records. In a zero-streaming system, any evidence that the cloud model needs must be uploaded from the device at query time. When a query is to be answered within a latency budget, the choice of what to upload determines whether device processing, transmission, and cloud inference together fit it.

We present \emph{Aperture}, a zero-streaming edge-cloud system for open-world video queries. It builds visual and text indexes on the device during recording and selects evidence for cloud inference when a query arrives. Under the same latency budget, Aperture aims to answer at least as accurately as a system that fetches frames for every query, while uploading fewer bytes per query. Realizing this design raises two challenges.

The first challenge is building both indexes while keeping pace with recording. Across repeated recording sessions, such as vehicle trips or robot shifts, indexing more slowly than recording can accumulate a backlog that the device may never clear. Sharing the limited compute of an edge device between both indexes limits the size of the encoder and of the captioner, as well as the length and frequency of the captions. Existing systems have shown the value of captions written without these limits, by a dedicated captioner trained to describe video clips~\cite{ataallah2024goldfish} or in an offline pass~\cite{cai2026cfd}. With no query available to guide captioning, it is unclear how well the short, sparse captions of a compact captioner serve as evidence and as an index.

The second challenge is coordinating evidence selection across the device and the cloud. The cloud model understands the query but sees only what the device uploads, while the device can search all captions and frames but runs only compact models. Evidence selection involves linked decisions on what to upload first, whether to answer from it, and, if more evidence is needed, where to find it and how much can be retrieved, transmitted, and processed within the remaining latency budget.

To address these challenges, this paper makes the following four contributions.
\begin{itemize}[leftmargin=*]
  \item We characterize the cost and effectiveness of evidence construction and retrieval for open-world video queries on an edge-cloud testbed. Our measurements show that retrieved frames are costly to upload and can miss relevant evidence, while short and sparse on-device captions remain useful for both answering and localization. These findings motivate local evidence construction and query-dependent selection across both modalities.
  \item We enable linked visual and text indexes to be built on the device at recording speed without ingestion uploads. The design reuses visual-index embeddings to adapt clip boundaries to both content changes and captioner throughput. Temporal links let visual retrieval select captions and let captions guide retrieval of the corresponding frames.
  \item We design a query-time mechanism for cross-tier evidence selection that couples caption-first answering and confidence-based escalation with cloud-guided localization and device retrieval. Sharing model state between caption answering and localization avoids rereading captions, while independent device retrieval extends the search beyond the uploaded text. Predicted device, transmission, and inference times determine how much pixel evidence to fetch under the remaining latency budget.
  \item We implement a prototype of Aperture that ingests 152.5 hours of video in real time. Under the same latency budget, it is 3.2 and 3.1 percentage points more accurate than a baseline that fetches frames for every query on CG-Bench~\cite{chen2024cgbench} and Video-MME~\cite{fu2025videomme}, respectively, with 44\% and 64\% less uplink data per query. Both advantages hold across the tested latency budgets from 2 to 6\,s and uplink rates from 2 to 50\,Mbps, and with a second cloud model.
\end{itemize}

%% file: sections/motivation.tex
\section{Background and Motivation}
\label{sec:motivation}

We consider a powered mobile platform that records video in sessions and stores the recordings locally. A cloud vision-language model (VLM) answers retrospective natural-language queries about the recorded footage. Whether a frame will be queried is unknown at capture time. We study what to index on the device and what to upload for each query under three costs, the \emph{response latency}, the \emph{uplink data volume}, and the \emph{cloud cost}. We approximate the cloud cost by the input tokens per query~\cite{google2026geminipricing}. Ingestion must also keep pace with recording using the device's resources.

We measure these costs using a real edge-cloud testbed. The edge device is a Jetson AGX Orin~\cite{nvidia2026jetsonorin} with 64\,GB of memory. The cloud server has a 20-core Intel Core Ultra 7 265K CPU, 64\,GB of system memory, and one NVIDIA RTX PRO 6000 Blackwell GPU with 96\,GB of memory. We run Qwen3.5-27B~\cite{qwen3.5} in bfloat16 on the cloud GPU. We shape the device-to-cloud uplink to 14\,Mbps, the global median mobile upload rate~\cite{speedtest}. Frames are downscaled when necessary to the pixel count of a $1280\times720$ frame, then encoded as JPEG at quality 75.

Our measurements use two video understanding benchmarks. CG-Bench~\cite{chen2024cgbench} focuses on long videos and provides evidence intervals for each query, allowing us to evaluate both answer accuracy and whether uploaded frames contain the relevant evidence. We select 100 videos (962 queries, 42.9 hours). Video-MME~\cite{fu2025videomme} spans diverse genres and durations, from 11 seconds to 1 hour. We select 60 videos from each of its short, medium, and long categories (540 queries, 49.6 hours). Together, these 280 videos and their 1{,}502 queries form our \emph{development set}.

\subsection{Zero-Streaming Fits Open-World Queries}
\label{sec:motivation:upload}

Video analytics systems have long treated uplink bandwidth as a scarce resource, reducing traffic by filtering frames on or near the camera~\cite{li2020reducto, zhang2015vigil, canel2019filterforward}, tuning encoding settings~\cite{zhang2018awstream, zhang2022casva, du2022accmpeg}, masking regions~\cite{liu2022adamask}, or letting the server request regions at higher quality~\cite{du2020server}. These systems remain pixel-centric. They still transmit video, incur uplink traffic that grows with recording duration, and use a known analytics task to determine which visual information to retain. Open-world queries arrive later and may concern any aspect of the video, so the device cannot rely on a predefined task to decide which visual content to discard.
\paragraph{Content-agnostic strawman solutions.} The simplest solution is to send the whole video file to a cloud VLM and let the model's default video preprocessing determine frame sampling and resolution. We consider two content-agnostic strawmen that differ only in when the video leaves the device. With \textbf{\emph{query-time uploading}}, the device uploads the video when the first query arrives. Later queries reuse the uploaded file, as in chat assistants and model services that accept video files~\cite{google2026geminiapps, google2026geminivideo}. With \textbf{\emph{ingestion-time streaming}}, the device streams the video to the cloud during ingestion. Both strawmen run video preprocessing and inference after each query arrives using the same default pipeline, yielding the same accuracy and input token counts. \Cref{tab:motiv_arch} lists their costs on the development set.

\begin{table}[t]
  \centering
  \caption{Edge-cloud architecture comparison. Times are medians and tokens are means per query. Query-time uploading is timed on the first query about a video.}
  \label{tab:motiv_arch}
  \footnotesize
  \setlength{\tabcolsep}{3pt}
  \begin{tabular}{lrrrrr}
    \toprule
     & Ingestion uplink & Total uplink & Input & Time & Acc. \\
     & (Mbps) & (GB) & tokens & (s) & (\%) \\
    \midrule
    \begin{tabular}[c]{@{}l@{}}Query-time\\ uploading\end{tabular} & 0 & 47.0 & 14.5k & 72.2 & 63.1 \\
    \addlinespace
    \begin{tabular}[c]{@{}l@{}}Ingestion-time\\ streaming\end{tabular} & 1.13 & 47.0 & 14.5k & 28.9 & 63.1 \\
    \addlinespace
    \begin{tabular}[c]{@{}l@{}}Ingestion-time\\ zero-streaming\end{tabular} & 0 & 1.52 & 12.6k & 7.1 & 62.8 \\
    \bottomrule
  \end{tabular}
\end{table}

Query-time uploading puts video transfer on the critical path of the first query about a video, resulting in a median response latency of 72\,s. Ingestion-time streaming avoids this upload wait but consumes 1.13\,Mbps of uplink bandwidth throughout recording for the development videos at their native bitrates. Streaming sends every byte, although most recorded video is never queried~\cite{xu2021diva, hsieh2018focus}, and queries about long videos often require only a short segment~\cite{chen2024cgbench, buch2022revisiting}. Even with the video already in the cloud, model service still takes a median of 28.9\,s, with frame extraction from the whole video alone taking a median of 22.8\,s.

\paragraph{Ingestion-time zero-streaming.} Retrospective video analytics systems index video before queries arrive to accelerate query processing~\cite{hsieh2018focus, agarwal2023boggart}, on servers that receive the whole video. DIVA~\cite{xu2021diva} keeps video on the camera and uploads nothing during ingestion. When a query arrives, small models rank the frames, and the camera uploads the most promising first. These systems support object-centric queries, such as detection and counting, rather than natural-language questions about objects, events, and relations.

Supporting VLM queries with an index built in advance requires a representation that is not tied to a fixed set of object classes. Image-text encoders such as CLIP~\cite{radford2021learning} map images and text into a shared embedding space, allowing query text to be matched against video frames. An index of frame embeddings built during ingestion can therefore retrieve relevant frames for later natural-language queries~\cite{romero2023zelda, ye2026venus}. Following this idea, our device embeds frames during recording using the image tower of the compact image-text encoder MobileCLIP2-S0~\cite{faghri2025mobileclip2}. At query time, the device embeds the query text, selects $k$ relevant and visually diverse frames using maximal marginal relevance~\cite{carbonell1998mmr}, and uploads them.

The last row of \cref{tab:motiv_arch} shows that this design uses no uplink during ingestion. We set $k$ to 16, the smallest power of two at which accuracy comes within a point of that of the default video input. A query then uploads 1.0\,MB, reads 13\% fewer input tokens, and is answered in about 7\,s at the median, because the device sends a few frames that are ready to read rather than a video to preprocess. The cloud model takes most of this time. At the query density of the development set, 16 queries per hour of video with every video queried, it moves 31$\times$ less data than either strawman.

\textbf{Observation 1.} \emph{When the uplink is limited and most recorded video is never queried, zero-streaming with an index built at ingestion time fits open-world queries about recorded video. With 16 retrieved frames per query, it comes within a point of the accuracy of the default video input with 31$\times$ less data.}

\subsection{Retrieved Frames Are Costly and Miss Evidence}
\label{sec:motivation:frames}

\begin{figure}[t]
  \centering
  \includegraphics[width=\linewidth]{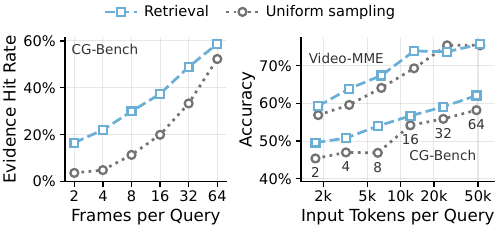}
  \caption{Visual retrieval against uniform sampling. Numbers give the frames per query.}
  \label{fig:motiv_frames}
\end{figure}

For each query, the frames that the device uploads determine both what the query costs and whether its evidence reaches the cloud. \Cref{fig:motiv_frames} varies the number of frames uploaded per query, $k$, from 2 to 64 and compares visual retrieval with uniform sampling, which takes $k$ evenly spaced frames from the video. The left panel shows the evidence hit rate, the share of CG-Bench queries for which at least one uploaded frame falls within an annotated evidence interval. The right panel plots answer accuracy on each benchmark against input tokens per query.

Uploading more frames improves both evidence hit rate and answer accuracy. As $k$ increases from 2 to 64, the evidence hit rate on CG-Bench rises from 16.5\% to 58.8\%. Over the same range, answer accuracy on the development set increases from 53.1\% to 67.0\%. These gains favor uploading as many frames as the budget allows. The improvement, however, is small relative to the added cost. Each frame adds about 60\,kB to the upload and about 800 input tokens for the cloud model, yet each doubling of $k$ improves accuracy by at most 4 points. From 8 to 64 frames, upload volume and input tokens increase roughly 8$\times$ to 4.1\,MB and 49.9k tokens, while accuracy improves by only 8.2 points.

Retrieval outperforms uniform sampling but still misses evidence for many queries. Recent work on long-video understanding has explored frame selection based on the query~\cite{liu2025bolt, tang2025adaptive, yu2025frame, buch2025flexible, wang2025videotree, wei2026gcr}. Across all tested values of $k$, retrieval achieves a higher evidence hit rate on CG-Bench and higher overall answer accuracy on the development set than uniform sampling. Yet even with 64 retrieved frames and 4.2\,MB uploaded per query, about two in five CG-Bench queries receive no frame from an annotated evidence interval. The index matches query text against whole-frame embeddings, but a high similarity score does not guarantee that a frame contains the evidence needed to answer the query.

\textbf{Observation 2.} \emph{Uploading more retrieved frames improves accuracy, but the gain is small for its cost, and even 64 frames miss the annotated evidence of two in five CG-Bench queries.}

\subsection{A Small On-Device VLM Writes Sparse but Useful Text}
\label{sec:motivation:text}

Captions can supply what retrieved frames miss. Prior work on long videos shows that captions and frames are complementary~\cite{cai2026cfd, lee2026carve, fan2024videoagent}. Clip captions summarize events over time, while frames preserve fine visual detail, so each answers queries that the other misses. Captions can also help locate relevant frames~\cite{wang2025videotree}, and they take far fewer bytes than the frames they describe. Existing systems, however, generate captions offline with dedicated or general-purpose captioners~\cite{zhao2023lavila, cai2026cfd, lee2026carve}, unconstrained by the pace of recording. In our setting, queries may arrive soon after a session ends, and sessions can follow one another. If captioning falls behind recording, captions may be unavailable when needed, and a backlog can accumulate across sessions. Generating captions only when a query arrives would put captioning on the query's critical path, while captioning in the cloud would require uploading frames. These constraints motivate generating captions on the device during ingestion, at the pace of recording.

Real-time captioning constrains model size, caption length, and caption frequency. The captioner must keep up with the recording on average while sharing device compute with the encoder of the visual index. On our Jetson AGX Orin prototype, even Qwen3.5-2B~\cite{qwen3.5} cannot caption every frame. Generating a 16-token caption for a single frame takes as long as recording about 23 frames at 30\,fps. With 8 frames per caption and at most 64 tokens, the 2B sustains one caption every 4.5\,s with headroom. Under the same settings, Qwen3.5-9B takes 10.2\,s per caption on average and would require more than 2$\times$ the recording time at this caption density. The resulting captions are short and sparse. We next examine whether they still provide useful evidence for the cloud model.

We caption each 4.5\,s segment of the development videos with Qwen3.5-2B, from 8 frames sampled within the segment and with at most 64 tokens per caption, and the cloud model answers each query from all captions of its video in chronological order. These captions raise accuracy by 16 to 24 points over the query alone, to between that of 8 and 32 retrieved frames on both benchmarks, while uploading only 55 to 88\,kB per query against about 500\,kB for 8 frames. In a smaller test, larger captioners do not consistently help. Reading all captions, however, costs the cloud model 2 to 4$\times$ the input tokens of 8 frames, which motivates selecting captions for each query.

\textbf{Observation 3.} \emph{On-device captions, though short and sparse, are useful evidence for the cloud model, answering about as well as 8 to 32 retrieved frames with far fewer bytes. To be cost-effective, however, they should be selected for each query.}

%% file: sections/design.tex
\section{The Design of Aperture}
\label{sec:design}

\subsection{Objective and Architecture}
\label{sec:design:overview}

\begin{figure}[t]
  \centering
  \includegraphics{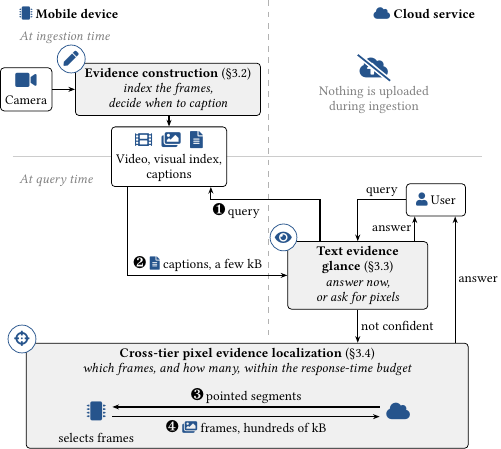}%
  \caption{Overview of Aperture. Each shaded box is a module and names the decision it makes.}
  \label{fig:overview}
\end{figure}

Given a latency budget, Aperture aims to upload fewer bytes per query while answering at least as accurately as a system that fetches frames for every query. Aperture keeps the zero-streaming architecture. As \cref{fig:overview} shows, the device prepares evidence while it records and uploads none of it until a query arrives.

As the device records video, it performs \emph{evidence construction and cross-indexing} (\cref{sec:design:ingest}). It embeds the frames for a visual index and reuses these embeddings to detect changes in content and cut the video into clips. The device adjusts the threshold for starting a new clip to keep pace with the compact VLM that generates the captions. Each caption is stored with its clip's time span, so a matching frame can retrieve its caption and a selected caption can lead back to frames from that clip.

When a query arrives at the cloud service, which runs the cloud model, the service forwards it to the device that holds the video~\stepno{1}, and the \emph{text evidence glance} begins (\cref{sec:design:gate}). The device searches its visual index for the frames that match the query and uploads the captions of the clips that contain them~\stepno{2}. The cloud model answers from the captions, and the cloud service computes a calibrated confidence from the probabilities of the answer options in the same forward pass. If the confidence is high enough, the service returns this answer to the user.

If the confidence is low, the query continues with \emph{cross-tier pixel evidence localization} (\cref{sec:design:frames}). The cloud model points to the caption segments most likely to hold the evidence~\stepno{3}, and the cloud service picks the largest number of frames that it expects to fetch and process in the remaining time. The device takes frames from the pointed segments, adds frames retrieved through its visual index and a lexical search over all captions to reach beyond what the cloud model has read, and uploads them~\stepno{4}. The cloud model then answers from the frames, and the service returns this answer to the user.

\subsection{Evidence Construction and Cross-Indexing}
\label{sec:design:ingest}

\paragraph{Pixel evidence and the visual index.} The device stores the video as recorded, and its frames are the pixel evidence. To make these frames searchable by future queries, the image tower of a lightweight CLIP-style image-text encoder~\cite{radford2021learning, tschannen2025siglip2, faghri2025mobileclip2} embeds the incoming frames at the pace of recording, and the embeddings form the visual index. At query time, the device embeds the query with the text tower and searches the stored embeddings, without embedding the video again.

\paragraph{Why a compact captioner.} A captioner on the device must keep pace with the recording while it shares the GPU with the encoder of the visual index, and on our prototype a 2B model does so while a 9B model does not (\cref{sec:motivation:text}). The concern with a captioner this small is whether its captions are too weak to serve as evidence. \Cref{tab:motiv_captioner} tests this on the development set. A 9B and a 27B captioner of the same family caption the same clips as the 2B, from the same frames of each clip. For each query, the cloud model then reads the captions of the same selected clips, so only the text of the captions differs. With the same limit of 64 tokens, the larger captioners are 0.6 to 1.9 points less accurate than the 2B on CG-Bench and within 1.4 points of it on Video-MME. With a limit of 256 tokens, at 3$\times$ the bytes per caption, they range from 0.4 points less to 2.2 points more accurate than the 2B. No larger captioner, with up to 12$\times$ the parameters, differs from the 2B by more than 2.2 points on either benchmark, so Aperture uses the 2B.

\begin{table}[t]
  \centering
  \caption{Captions as evidence on the development set. Each row names the captioner and its limit on output tokens. Bytes are the median size of a caption's text.}
  \label{tab:motiv_captioner}
  \footnotesize
  \begin{tabular}{@{}lrrrr@{}}
    \toprule
     & \multicolumn{2}{c}{Accuracy (\%)} & \multicolumn{2}{c}{Bytes} \\
    \cmidrule(lr){2-3}\cmidrule(lr){4-5}
    Captioner & CG-Bench & Video-MME & CG-Bench & Video-MME \\
    \midrule
    2B, 64 tokens & 53.4 & 67.8 & 207 & 208 \\
    9B, 64 tokens & 52.8 & 66.4 & 261 & 266 \\
    9B, 256 tokens & 55.6 & 68.9 & 631 & 649 \\
    27B, 64 tokens & 51.5 & 67.9 & 284 & 288 \\
    27B, 256 tokens & 53.0 & 69.5 & 658 & 675 \\
    \bottomrule
  \end{tabular}
\end{table}

\paragraph{Captions at the pace of recording.} The captioner can write only one short caption every few seconds, so each caption covers a clip of the video. With fixed-length clips, a single caption may have to describe two different scenes, while several successive captions may describe nearly identical footage. Aperture instead chooses the clip boundaries from the frame embeddings that the visual index already holds. It compares the embedding of each incoming frame with that of the first frame of the current clip, and when their cosine similarity falls below a threshold $\theta$, it closes the current clip and starts a new one. Every clip has a minimum and a maximum length, and in a long scene that does not change, the device takes a further clip at regular intervals.

Rapid visual changes can produce clips faster than the captioner can process them. The device therefore adjusts the threshold $\theta$ as it runs. It lowers $\theta$ while clips open faster than a target rate and raises it while they open more slowly, and the target rate follows the rate at which the captioner has recently written captions, so clips open on average no faster than the captioner captions them. A burst of scene changes can leave several clips waiting despite this adjustment. The captioner then takes the newest clip first and skips a clip that has waited longer than a set limit, so the backlog stays bounded. The captioner writes each caption from $n$ frames sampled across its clip.

\paragraph{Cross-indexing.} Each caption is stored with the time span of its clip, which ties it to the frames it describes. The two modalities differ in how they cover time. An entry of the visual index gives the exact time of one frame, but its embedding represents only what is visible at that moment. A caption describes what happens over the few seconds of its clip, but not when within the clip. The time spans let the device move from one modality to the other. From a frame that matches a query, it finds the caption of the clip that contains the frame, and from a caption, it finds the frames of its clip.

\subsection{Text Evidence Glance}
\label{sec:design:gate}

The text glance selects its captions through the visual index. When the device receives a query, it embeds the query text with the text tower of the encoder of the visual index and ranks the indexed frames by their similarity to the query with maximal marginal relevance~\cite{carbonell1998mmr}. It then selects the captions of the clips that contain the highest-ranked frames. The comparisons in this subsection take their frames from the same ranking, so that captions and frames are retrieved in the same way.

\begin{figure}[t]
  \centering
  \includegraphics[width=\linewidth]{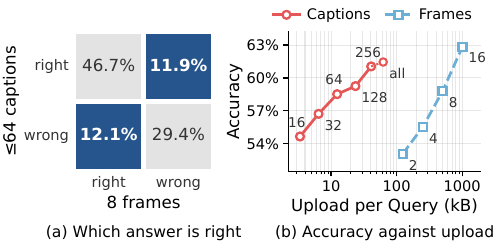}
  \caption{Captions and frames as evidence on the development set. A label in (b) gives the number of captions or frames of its point.}
  \label{fig:motiv_evidence}
\end{figure}

\paragraph{Captions and frames answer different queries.}\label{sec:design:needpixels} \Cref{fig:motiv_evidence}(a) compares, for every development query, the answer that the cloud model gives from 64 captions (or all captions of a video that has fewer) with the answer that it gives from 8 frames. The two modalities reach nearly the same accuracy, 58.5\% with captions and 58.8\% with frames, but each is right on queries where the other is wrong. Only the frames answer 12.1\% of the queries correctly, and only the captions 11.9\%. Doubling the evidence of one modality, to 128 captions or to 16 frames, changes whether the answer is correct for only 7.8\% and 12.2\% of the queries, respectively, while switching the modality changes it for 24.0\%. A system that knew which modality to use for each query would reach 70.6\%. Both modalities are therefore worth having, which motivates choosing between them for each query.

\paragraph{Why text first.}\label{sec:design:whytext} \Cref{fig:motiv_evidence}(b) plots the accuracy of the cloud model against the data uploaded per query, for the same development queries. The 64 captions and the 8 frames reach about the same accuracy, but the captions take 12.4\,kB per query on average and the frames 41$\times$ as many bytes. Aperture therefore starts with the captions. A query that the captions answer uploads no frames, and for a query that goes on to frames, the captions add little to its upload.

\paragraph{How many captions.} Sending more captions makes this first step considerably more expensive. In \cref{fig:motiv_evidence}(b), raising their number from 64 to 256 adds 2.5 points of accuracy but more than triples the text that a query uploads and that the cloud model reads on average. Even with all captions of a video, the accuracy stays below that with 16 frames. The device therefore uploads at most $K$ captions for a query, and we set $K = 64$. The cloud model reads them in temporal order, each with a segment number and its time span.

\paragraph{Confidence of the answer.} The decision to fetch frames is made before any frame is seen, so Aperture takes it from a signal that the first answer already carries, the confidence of the cloud model in that answer. Reading such a confidence from the answer token or from the answer distribution is established in video question answering~\cite{plou2026falconeye, lian2026mmmem}. For the multiple-choice queries that we evaluate, the answer is a single option letter.\footnote{For an open-ended answer, a score for this decision can be computed from the token-level probabilities of the generated answer~\cite{gupta2024cascades} or from how far sampled answers agree in meaning~\cite{kuhn2023semantic}. Such a score is not a calibrated probability and needs its own threshold. The benchmarks in our evaluation use multiple-choice queries.} Aperture asks for that letter as a forced choice and reads the log-probability $z_q(o)$ of every option letter $o$ of a query $q$ from the same forward pass, so the confidence costs no extra call and no extra tokens. A single temperature $T$ rescales the log-probabilities before the softmax~\cite{guo2017calibration}, which gives option $o$ the probability
\begin{equation}
  p_q(o; T) = \frac{\exp\bigl(z_q(o)/T\bigr)}{\sum_{o'} \exp\bigl(z_q(o')/T\bigr)}.
  \label{eq:conf}
\end{equation}
The answer is the most likely option, and its confidence is $c_q = \max_o p_q(o; T)$. Without rescaling, at $T = 1$, the confidences are badly calibrated, and on the development set answers given with a confidence above 0.9 are correct only 83\% of the time. We fit $T$ on the development set $D$ by minimizing the negative log-likelihood of the correct option $y_q$,
\begin{equation}
  T = \operatorname*{arg\,min}_{T' > 0} \; -\sum_{q \in D} \log p_q(y_q; T').
  \label{eq:temp}
\end{equation}
The fit gives $T = 2$ after rounding, and with this temperature the expected calibration error drops from 0.166 to 0.019. The calibrated confidence then estimates the probability that the answer from the captions is correct.

\paragraph{Threshold.} The calibrated confidence becomes a decision through a threshold $\tau$, as in the confidence-based deferral of model cascades~\cite{jitkrittum2023cascade,gupta2024cascades}. Aperture returns the answer from the captions when $c_q \ge \tau$, and any other query moves on to pixel evidence localization. To choose $\tau$, we answer every development query both from the captions and from frames, and take the threshold at which the rule is most accurate,
\begin{equation}
  \tau = \operatorname*{arg\,max}_{\tau'} \sum_{q \in D} \bigl[ \mathbbm{1}(c_q \ge \tau')\, a^{\mathrm{C}}_q + \mathbbm{1}(c_q < \tau')\, a^{\mathrm{F}}_q \bigr],
  \label{eq:tau}
\end{equation}
where $a^{\mathrm{C}}_q$ is 1 if the answer from the captions is correct and 0 otherwise, and $a^{\mathrm{F}}_q$ is the same for the answer from frames. The sum is the number of development queries that the rule with threshold $\tau'$ answers correctly. Among thresholds with the same sum we take the lowest, which sends the fewest queries to pixel evidence localization. This gives $\tau = 0.65$ after rounding.

\subsection{Cross-Tier Pixel Evidence Localization}
\label{sec:design:frames}

\begin{figure}[t]
  \centering
  \includegraphics{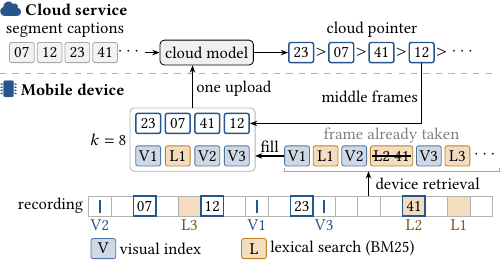}
  \caption{Pixel evidence localization.}
  \label{fig:localize}
\end{figure}

A query whose confidence is below $\tau$ is \emph{escalated}. For such a query, the cloud model ranks the segments whose captions it has read by how likely each is to hold the evidence, a ranking that we call the \emph{cloud pointer}. Independently, the device ranks the frames of the whole recording, interleaving frames from its visual index with the frames of clips whose captions match the query in a lexical search with BM25~\cite{robertson2009bm25}, a ranking that we call \emph{device retrieval}. The cloud service sets the number of frames from the time that remains in the latency budget. The device takes the middle frame of each segment in the order of the cloud pointer for up to half of these frames. The remaining frames, the \emph{fill}, come from device retrieval, which skips frames already taken. The device uploads all of them at once. \Cref{fig:localize} shows an example with 8 frames.

\begin{figure}[t]
  \centering
  \includegraphics[width=\linewidth]{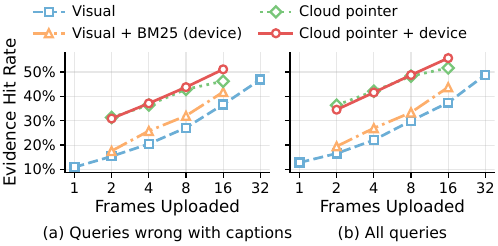}
  \caption{Evidence hit rate by how frames are located.}
  \label{fig:motiv_locate}
\end{figure}

\paragraph{Why combine the cloud pointer with device retrieval.}\label{sec:design:whylocate} A caption can identify the event that a query refers to while it omits the detail that answers the query. A query may ask, for example, what color the toolbox was that a mechanic unloaded from a van. A caption that describes a worker lifting a case of tools out of a vehicle leaves the color unknown, but it points to a promising clip, and the clip's time span tells the device where to look (\cref{sec:design:ingest}). The query and the caption share almost no words, but the cloud model can match them despite the different wording. The cloud pointer, however, can rank only the segments whose captions the cloud model has read, and it can rank a relevant segment low if its caption omits the identifying cue. In both cases, device retrieval adds further candidates. The lexical search covers all captions of the recording, including those never uploaded. The visual index matches the query against the frame embeddings, so it can find details missing from the captions.

\Cref{fig:motiv_locate} plots the evidence hit rate on the CG-Bench development queries, the share of queries for which at least one uploaded frame falls within an annotated evidence interval. If a caption can identify an event while it omits the detail that answers the query, captions that fail to answer a query may point to its evidence. \Cref{fig:motiv_locate}(a) tests this on the queries that 64 captions answer wrongly. There, 8 frames from the cloud pointer reach a hit rate of 42.9\%, against 27.1\% for the visual index and 32.0\% for device retrieval. Through the cloud pointer, captions that fail to answer a query thus locate its evidence more often than device retrieval does. With up to 8 frames, the cloud pointer combined with device retrieval reaches a hit rate within 1 point of the cloud pointer alone, and with 16 frames it is about 5 points higher. \Cref{fig:motiv_locate}(b) shows the same trend over all queries, with a gain of about 4 points at 16 frames. Device retrieval thus finds the evidence of some queries that the cloud pointer misses even with 16 frames, and giving it part of the frames costs little when few frames are uploaded. Aperture therefore combines the two.

\begin{figure}[t]
  \centering
  \includegraphics{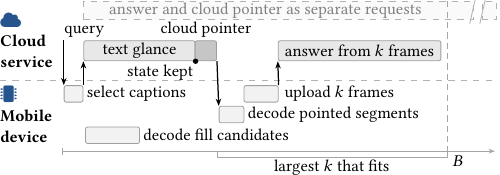}
  \caption{Timeline of an escalated query.}
  \label{fig:timeline}
\end{figure}

\paragraph{Choosing the number of frames.}\label{sec:design:budget} The latency budget $B$ is a target for the time from when the cloud service receives a query until the answer is ready there. Every query begins with the text glance, and $B$ only sets how many frames an escalated query uploads. For an escalated query $q$, the cloud service chooses the number of frames when the cloud pointer is ready. It takes the elapsed time $t^{\mathrm{el}}_q$, predicts the remaining time $\hat{r}_q(k)$ with $k$ frames, and chooses
\begin{equation}
  \begin{aligned}
    k_q &= \max \bigl\{ k \in \{1, \dots, k_{\max}\} : t^{\mathrm{el}}_q + \hat{r}_q(k) \le B \bigr\}, \\
    \hat{r}_q(k) &= \hat{t}^{\mathrm{dev}}_q(k) + \hat{t}^{\mathrm{up}}_q(k) + \hat{t}^{\mathrm{ans}}_q(k), \\
    \hat{t}^{\mathrm{dev}}_q(k) &= \hat{t}^{\mathrm{down}} + \max \bigl( \hat{d}_q(k),\, \hat{s}_q \bigr).
  \end{aligned}
  \label{eq:plan}
\end{equation}
Here, $\hat{t}^{\mathrm{up}}_q(k)$ and $\hat{t}^{\mathrm{ans}}_q(k)$ are the predicted times to upload $k$ frames and to answer from them. Because the fill does not depend on the cloud pointer, the device starts decoding the fill candidates while the cloud model reads the captions. Let $\hat{d}_q(k)$ be the predicted time to decode the frames of the pointed segments and $\hat{s}_q$ the predicted time to finish the fill decoding once the cloud pointer reaches the device. The two decodings can overlap, so the device time $\hat{t}^{\mathrm{dev}}_q(k)$ is the time $\hat{t}^{\mathrm{down}}$ to send the cloud pointer to the device plus the longer of the two. \Cref{fig:timeline} shows these steps for one escalated query. Aperture takes the largest $k$ that satisfies the predicted constraint, because accuracy tends to rise with the number of frames (\cref{sec:motivation:frames}). When no $k$ does, Aperture returns the answer from the captions without uploading frames. Cost models profiled offline predict these times from information available at query time, namely the resolution, codec, bitrate, and frame rate of the stored video, the measured uplink rate, and the input tokens of $k$ frames.

\paragraph{Reusing the text glance for the cloud pointer.} A direct way to obtain the cloud pointer is to call the cloud model again once a query is escalated. Without reuse, this second call reads the query and all captions again, which costs computation and time. Its time delays the response, since the device can decode the frames of the pointed segments only after the cloud pointer arrives. In \cref{eq:plan}, the time of this second call is part of the elapsed time $t^{\mathrm{el}}_q$, so the longer it takes, the fewer frames fit within $B$. An example is shown in \cref{fig:timeline}, where requesting the answer and the cloud pointer separately takes longer than $B$. Fortunately, in the text glance the cloud model has already read everything that the cloud pointer needs. Aperture therefore reuses this context instead of reading it again, as prefix caching does across requests in large language model serving~\cite{kwon2023efficient, zheng2024sglang}, and computes the cloud pointer in the same request as the text glance. The prompt of the text glance lists the captions, each labeled with the number of its segment, and the query with its options. The cloud service reads this prompt once, keeps the model's state after it, and scores the option letters from this state, which gives the answer and its confidence $c_q$. When $c_q \ge \tau$ the request ends.

For an escalated query, the cloud service continues the conversation with a question asking which segment is most likely to contain the evidence needed to answer the query. To construct the cloud pointer, it scores candidate segment numbers using the model state retained from the text glance. For a two-digit number, the cloud service first scores the valid first digits and retains the most likely ones. It then conditions on each retained first digit to score the valid second digits. For example, if the first digit 2 is retained, segment 23 receives the score $\log p(2) + \log p(3 \mid 2)$. At each step, probabilities are normalized over digits that extend the current prefix toward an existing segment number. The cloud service ranks the resulting candidate segments to form the cloud pointer. Longer numbers can be scored in the same manner, one digit at a time. All candidate evaluations reuse the query-and-caption context, so the captions are processed only once for answering and localization.

%% file: sections/implementation.tex
\section{System Implementation}
\label{sec:impl}

The prototype, about 3{,}300 lines of Python, runs on the testbed of \cref{sec:motivation}, with a Jetson AGX Orin as the device and a server with an NVIDIA RTX PRO 6000 Blackwell GPU in the cloud. Ingestion runs two models on the GPU of the device at the same time. The visual index uses the image tower of MobileCLIP2-S0~\cite{faghri2025mobileclip2} and stores one 512-dimensional half-precision vector per indexed frame. The captioner, Qwen3.5-2B~\cite{qwen3.5}, writes a caption of at most 64 tokens from $n = 8$ frames spread over a clip of 1 to 8\,s. We feed the device by replaying the benchmarks' source videos through its hardware decoder at their native frame rate, so the device receives frames at the same pace as from a camera. At query time the device extracts the requested frames from the stored video by using OpenCV with an FFmpeg backend on its CPU.

The cloud model, Qwen3.5-27B~\cite{qwen3.5}, is served by a small HTTP server built on Hugging Face Transformers~\cite{wolf2020transformers}. The HTTP server returns the next-token log-probabilities of the option letters and of the digits of segment numbers, and it keeps the model's state after the prompt of the text glance, so that the cloud pointer continues from it. The device keeps one TCP connection open to the cloud service. We shape the link on the cloud server with Linux tc and netem to the global median mobile values of the Speedtest Global Index~\cite{speedtest}, 14\,Mbps on the uplink from the device to the cloud, 113\,Mbps on the downlink from the cloud to the device, and a round-trip time of 24\,ms.

%% file: sections/evaluation.tex
\section{Evaluation}
\label{sec:eval}

\subsection{Experimental Setup}
\label{sec:eval:setup}

\paragraph{Evaluation benchmarks.} We evaluate Aperture on a held-out evaluation set from the two benchmarks of the development set, CG-Bench~\cite{chen2024cgbench} and Video-MME~\cite{fu2025videomme}, whose queries are multiple choice. As in the development set, the CG-Bench videos come from the 6 domains closest to the recordings that Aperture targets, such as life records, driving, and embodied tasks, and last 10 to 60 minutes. The evaluation set draws 200 of them (2{,}017 queries, 83.9 hours) in proportion to the size of each domain and spread over the video lengths within it, and 80 Video-MME videos from each of the short, medium, and long categories (720 queries, 68.6 hours). We made all design choices and chose all parameters using only the development set, which contains none of these videos.

\begin{figure*}[t]
  \centering
  \includegraphics[width=\textwidth]{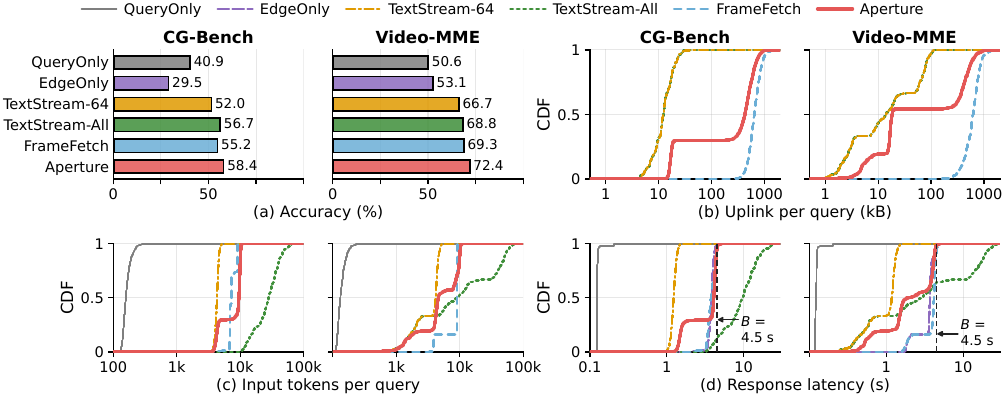}
  \caption{Overall performance of Aperture and the baselines.}
  \label{fig:e2e}
\end{figure*}

\paragraph{Baselines.} We compare Aperture with four baselines.
\begin{itemize}[leftmargin=*]
  \item \emph{QueryOnly} is a language-only baseline, in which the cloud model answers from the text of the query alone.
  \item \emph{EdgeOnly} stands for answering entirely on the device with a compact VLM. The device keeps the embedding of every indexed frame, retrieves $k$ frames for each query with maximal marginal relevance, answers from them with its 2B model, and uploads nothing.
  \item \emph{TextStream} stands for edge-cloud systems that send captions to the cloud while the video is recorded, such as CoVStream~\cite{liu2026covstream}. The device runs only the 2B captioner, without the visual index. It captions contiguous spans of 3.5\,s, each from 8 frames and with at most 64 tokens, and streams every caption to the cloud as it is written. At query time the cloud model reads, in time order, the 64 captions that BM25~\cite{robertson2009bm25} ranks highest for the query (\emph{TextStream-64}) or every caption of the recording (\emph{TextStream-All}).
  \item \emph{FrameFetch} stands for edge-cloud systems that index frames on the device and upload retrieved frames for each query, such as Venus~\cite{ye2026venus}. The device retrieves $k$ frames as in EdgeOnly, at the same resolution, and uploads them. EdgeOnly and FrameFetch use the visual index of Aperture.
\end{itemize}

\paragraph{Methodology.} Each video of the evaluation set stands for one recorded session. The device ingests the 440 videos, 152.5 hours in total, by real-time replay of the source files. Every query is posed after the replay of its video and is answered only from what the device wrote during the replay and from frames extracted from the stored video on demand. We run every query of Aperture, FrameFetch, and EdgeOnly on the device over the shaped link. The default latency budget is $B = 4.5$\,s, and every experiment uses it except the one that varies the budget. For a query that fetches frames, each of these methods takes the largest even number of frames $k$ whose predicted response latency fits within $B$, up to $k_{\max} = 16$. FrameFetch and EdgeOnly predict the response latency with Aperture's cost models, each applied to its own steps.

\paragraph{Metrics.} We report four metrics. \emph{Accuracy} is the share of queries answered with the correct option. \emph{Uplink evidence per query} is the number of bytes that the device sends to the cloud to answer a query, namely the captions and the JPEG frames, and it measures what a query costs on the network. TextStream uploads its captions while the video is recorded, before any query arrives. For a video whose captions take $S$ bytes and that has $n$ queries, we count $S/n$ bytes for each query. \emph{Input tokens per query} is the number of prompt tokens over all requests that the cloud model serves for a query, and it measures what a query costs in the cloud. \emph{Response latency} is the time from when the cloud service receives a query until the answer is ready there, as measured on the clock of the cloud service. When a sentence gives two values of a metric without naming the benchmarks, the first is for CG-Bench and the second for Video-MME.

\begin{table*}[t]
  \centering
  \caption{Ablations of Aperture. Uplink, tokens, and latency are means per query. The columns $\le B$ give the share of queries that meet the budget.}
  \label{tab:ablation}
  \small
  \setlength{\tabcolsep}{4.7pt}
  \begin{tabular}{@{}lrrrrrrrrrr@{}}
    \toprule
     & \multicolumn{5}{c}{CG-Bench} & \multicolumn{5}{c}{Video-MME} \\
    \cmidrule(lr){2-6}\cmidrule(l){7-11}
    Method & Acc.\ (\%) & Uplink (kB) & Tokens & Latency (s) & $\le B$ (\%) & Acc.\ (\%) & Uplink (kB) & Tokens & Latency (s) & $\le B$ (\%) \\
    \midrule
    Aperture & 58.4 & 373 & 8{,}068 & 3.41 & 94.9 & 72.4 & 227 & 5{,}972 & 2.49 & 98.8 \\
    \midrule
    \emph{Glance Alone} & 54.3 & 17 & 4{,}276 & 1.52 & 100.0 & 67.9 & 13 & 3{,}351 & 1.27 & 99.9 \\
    \emph{No Glance} & 59.0 & 552 & 9{,}890 & 4.11 & 95.3 & 72.9 & 488 & 9{,}335 & 3.84 & 94.7 \\
    \emph{Cloud Pointer Only} & 59.0 & 358 & 7{,}793 & 3.40 & 91.9 & 70.8 & 232 & 5{,}934 & 2.53 & 96.4 \\
    \emph{Device Retrieval Only} & 57.3 & 445 & 8{,}938 & 3.41 & 92.0 & 71.5 & 269 & 6{,}551 & 2.47 & 96.0 \\
    \emph{Prompted Router} & 56.5 & 178 & 6{,}025 & 2.50 & 96.8 & 69.3 & 69 & 4{,}056 & 1.69 & 99.4 \\
    \bottomrule
  \end{tabular}
\end{table*}

\subsection{Overall Performance}
\label{sec:eval:e2e}
\Cref{fig:e2e} compares Aperture with the baselines at the default budget of 4.5\,s. Aperture is more accurate than every baseline on both benchmarks. Among the baselines, EdgeOnly costs the network and the cloud nothing, since it uploads no evidence and uses no cloud model, but its 2B model is too inaccurate to answer alone. It answers 29.5\% of the CG-Bench queries and 53.1\% of the Video-MME queries correctly, and on CG-Bench this is 11.4 points below QueryOnly. QueryOnly, at 40.9\% and 50.6\%, marks what the cloud model answers without any evidence.

At the query rates of our evaluation sets, TextStream uploads less than FrameFetch and Aperture, which upload their evidence at query time. The captions that it uploads during recording, at 0.71\,kbps, amount to 13.2\,kB per query on CG-Bench and 30.7\,kB on Video-MME. TextStream-64 is 11.1 and 16.1 points more accurate than QueryOnly, so the captions are useful evidence. TextStream-All reads every caption of the recording and gains another 4.7 and 2.1 points, at a high cost in the cloud. As \cref{fig:e2e}(c) shows, it reads more input tokens than any other method, and its mean response latency is 10.25 and 7.02\,s, above the budget on both. Evidence that is not selected is thus too costly to read, even as text.

Unlike TextStream, which uses only text, FrameFetch uses only pixel evidence, which the device uploads at query time. It reaches accuracy comparable to that of TextStream-All on both benchmarks with only 26\% of its input tokens on CG-Bench and 42\% on Video-MME. Aperture combines text and pixel evidence. It answers from the captions first and fetches frames only when its confidence in this answer is low. It is more accurate than both baselines, by 1.7 and 3.6 points over TextStream-All and by 3.2 and 3.1 points over FrameFetch. On the 1{,}418 escalated queries of CG-Bench, Aperture leads FrameFetch by 2.5 points. A likely reason is more accurate evidence localization. Its evidence hit rate on these queries is 46.1\% with 8.7 frames per query on average, against 35.3\% for FrameFetch with 12.2 frames.

A query of Aperture ends at the glance or is escalated, and these two paths explain the steps in Aperture's distributions in \cref{fig:e2e}(b), (c), and (d). The queries that end at the glance, 30\% on CG-Bench and 54\% on Video-MME, upload only captions, read about as many input tokens as a query of TextStream-64, and return after a median of 1.48 and 1.44\,s. The escalated queries upload frames, the cloud model reads both kinds of evidence for them, and they return after a median of 4.20 and 4.04\,s. Over all queries, Aperture uploads 44\% less evidence than FrameFetch on CG-Bench and 64\% less on Video-MME, and it reads less than a third of the input tokens of TextStream-All. Against FrameFetch, it reads 6\% more input tokens on CG-Bench and 28\% fewer on Video-MME. Lowering the threshold reduces this cost. In a post hoc analysis, when we lower the threshold on the same evaluation runs until Aperture reads as many input tokens as FrameFetch on CG-Bench, it is 2.7 points more accurate than FrameFetch and uploads about half as much evidence. The queries that end at the glance also lower the mean response latency, which is 3.41\,s on CG-Bench and 2.49\,s on Video-MME, against 3.84 and 3.83\,s for FrameFetch. Aperture meets the budget for 94.9\% and 98.8\% of the queries, against 92.8\% and 92.6\% for FrameFetch.

\subsection{Ablation Study}
\label{sec:eval:ablation}
\newsavebox{\sensfigbox}
\begin{figure*}[t]
  \sbox{\sensfigbox}{\includegraphics[width=322.2pt]{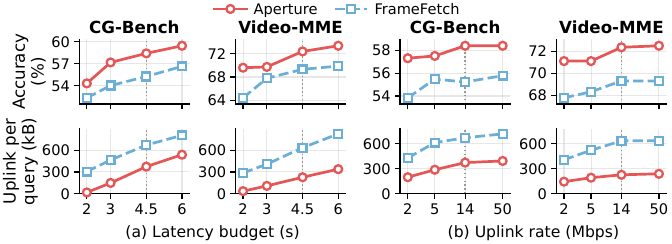}}%
  \begin{minipage}[b]{322.2pt}
    \centering
    \usebox{\sensfigbox}
    \caption{Sensitivity to the latency budget and the uplink rate, on the device. Dotted lines mark the defaults.}
    \label{fig:sens}
  \end{minipage}\hfill
  \begin{minipage}[b]{177pt}
    \centering
    \footnotesize
    \setlength{\tabcolsep}{4.5pt}
    \renewcommand{\arraystretch}{1.0}
    \parbox[b][\ht\sensfigbox][c]{\linewidth}{\centering
    \begin{tabular}{@{}lrrrr@{}}
      \toprule
       & Acc. & Uplink & Tokens & Latency \\
       & (\%) & (kB) & & (s) \\
      \midrule
      \multicolumn{5}{@{}l}{CG-Bench} \\
      \quad FrameFetch & 54.2 & 670 & 4{,}854 & 3.84 \\
      \quad Aperture & 58.2 & 323 & 6{,}399 & 3.35 \\
      \midrule
      \multicolumn{5}{@{}l}{Video-MME} \\
      \quad FrameFetch & 68.8 & 632 & 5{,}049 & 3.78 \\
      \quad Aperture & 71.4 & 173 & 4{,}520 & 2.25 \\
      \bottomrule
    \end{tabular}}%
    \captionsetup{type=table,position=bottom}%
    \caption{Aperture and FrameFetch with Gemma~4 31B as the cloud model.}
    \label{tab:gemma-main}
  \end{minipage}
\end{figure*}

Each variant in \cref{tab:ablation} removes or replaces one part of Aperture and is evaluated at the default budget, with the cost models applied to its own steps. As the table shows, escalation raises accuracy, and the glance saves cost at almost no loss of accuracy. Without escalation, \emph{Glance Alone} answers every query from the captions and is 4.1 points less accurate than Aperture on CG-Bench and 4.5 points on Video-MME. Without the glance, \emph{No Glance} reads the captions only to compute the cloud pointer and fetches frames for every query. It gains only 0.6 and 0.5 points of accuracy, while its input tokens rise by 23\% and 56\% and its mean response latency rises by 0.70\,s on CG-Bench and 1.35\,s on Video-MME.

The cloud pointer improves evidence localization, and the fill saves time on the device. Without the cloud pointer, \emph{Device Retrieval Only} uploads more evidence, yet it is 1.1 and 0.9 points less accurate than Aperture, and its evidence hit rate on the escalated queries of CG-Bench is 35.5\%, against 46.1\% for Aperture. Without the fill, \emph{Cloud Pointer Only} decodes every frame after the cloud pointer arrives, whereas Aperture decodes the fill while the cloud model reads the captions. \emph{Cloud Pointer Only} then meets the budget for only 91.9\% and 96.4\% of the queries, against 94.9\% and 98.8\% for Aperture, and it is 1.6 points less accurate on Video-MME and 0.6 points more accurate on CG-Bench. Aperture limits the share of frames from the cloud pointer to half for every query, and choosing this share for each query may raise accuracy further.

\emph{Prompted Router} changes only the decision to escalate. Instead of comparing the calibrated confidence of the glance answer with the threshold, it asks the cloud model, in one more turn after the glance, whether it needs frames to answer the query~\cite{cai2026cfd}. The cloud model asks for frames for only 33\% and 11\% of the queries on CG-Bench and Video-MME, whereas the threshold escalates 70\% and 46\%. On the queries where it asks for no frames and the threshold escalates, fewer than half of its answers from the captions are correct, and Aperture's answers with frames are 4.9 and 8.4 points more accurate. \emph{Prompted Router} is thus 1.9 and 3.1 points less accurate than Aperture, and it costs less only because it fetches fewer frames. Asked directly, the cloud model is overconfident in its answers from the captions and does not judge reliably whether it needs frames.

\subsection{Sensitivity Analysis}
\label{sec:eval:sens}
\paragraph{Sensitivity to the latency budget.} \Cref{fig:sens}(a) compares Aperture and FrameFetch across latency budgets of 2, 3, 4.5, and 6\,s. Across these budgets, Aperture improves accuracy over FrameFetch by 2.0 to 3.2 points on CG-Bench and 1.9 to 5.1 points on Video-MME, while reducing uplink data by 33\% to 94\% and 59\% to 88\%, respectively. Both methods upload more frames as the budget increases. At a 2\,s budget, however, the cost models predict that fetching even one frame and answering from it would exceed the time remaining after the glance for nearly all queries below the confidence threshold on CG-Bench. Aperture therefore returns their answers from the captions. It uploads only 17\,kB per query on average, yet remains 2.0 points more accurate than FrameFetch, which uploads 304\,kB per query. On CG-Bench, Aperture also achieves higher accuracy with a 3\,s budget than FrameFetch with 6\,s, while uploading only 18\% as much data.

\paragraph{Sensitivity to the uplink rate.} \Cref{fig:sens}(b) compares the two methods at the default budget across uplink rates of 2, 5, 14, and 50\,Mbps. A higher uplink rate lets both methods upload more frames within the budget, but improves accuracy only modestly. From 2 to 50\,Mbps, accuracy increases by 1.1 and 1.4 points for Aperture on CG-Bench and Video-MME, respectively, compared with 2.0 and 1.5 points for FrameFetch. At every rate, Aperture is 2.0 to 3.5 points more accurate than FrameFetch, while uploading about half as much data on CG-Bench and a little over a third as much on Video-MME. Aperture's advantages therefore do not depend on a slow uplink.

\paragraph{Sensitivity to the cloud model.} To test whether the design depends on a particular cloud model, we evaluate Aperture and FrameFetch on the device at the default settings with Gemma~4 31B~\cite{gemmateam2026gemma4} in place of Qwen3.5-27B. For Gemma, the temperature, the threshold, and the cloud terms of the cost models are determined again on the development set by the same procedure. As \cref{tab:gemma-main} shows, Aperture is 4.0 and 2.6 points more accurate than FrameFetch while uploading 52\% and 73\% less evidence. The accuracy and uplink advantages of Aperture are thus not specific to one cloud model.

\subsection{On-Device Overhead}
\label{sec:eval:device}

\paragraph{Keeping pace.} The encoder of the visual index embeds every decoded frame of the 420 videos recorded at up to 30\,fps and at least 64\% of the source frames of the other 20 videos, which are recorded at 50 or 60\,fps. The captioner writes 13.4 captions per minute of video on CG-Bench and 14.2 on Video-MME, at the median over videos. It skips clips that have waited more than 15\,s, 6.1\% of the clips on CG-Bench and 5.6\% on Video-MME. A caption is written a median of 3.2\,s after its clip closes on CG-Bench and 3.1\,s on Video-MME. Under this policy, the lag remains stable over long recordings. After a video ends, its last caption is written at most 10.6\,s later, so a session can be queried seconds later.

\paragraph{Power and storage.} With the device clocks pinned at their maximum frequencies, the module draws 31.7\,W on average during ingestion and 46.7\,W at the 95th percentile, against 11.7\,W with no model loaded. In a separate run of 50 queries per benchmark, we measure the energy that a query costs the device above idle. With Aperture, the median is 17.9\,J on CG-Bench and 12.4\,J on Video-MME. With FrameFetch, it is 12.3\,J on CG-Bench and 8.3\,J on Video-MME, and with EdgeOnly it exceeds 140\,J on both benchmarks. The visual index takes 111\,MB and 102\,MB per hour of the CG-Bench and Video-MME evaluation videos, about 15\% and about a quarter of the source video as stored. FrameFetch uses the same index, and Aperture additionally stores the captions, which take 0.74 and 0.75\,MB per hour.

%% file: sections/conclusion.tex
\section{Conclusion}
\label{sec:conclusion}
We presented Aperture, a zero-streaming edge-cloud system for retrospective open-world video queries. Aperture retains video locally and builds linked visual and text indexes at recording speed, allowing each query to guide what evidence crosses the network. Short on-device captions serve both as compact evidence for answering and as a guide to visual evidence when further detail is needed. Calibrated confidence governs escalation, while cloud-guided localization and device retrieval over the full recording select the frames to upload within the remaining latency budget. Evaluation of a real-device prototype on two benchmarks shows that Aperture is more accurate than all four baselines. Against the baseline that fetches frames for every query, it also uploads less data under the same latency budget, and both advantages persist across the tested latency budgets, uplink rates, and cloud models.